\documentclass[preprint,12pt]{elsarticle}

\usepackage{booktabs}
\usepackage{array}
\usepackage{url}
\usepackage{hyperref}
\usepackage{graphicx}
\usepackage{xcolor}

\journal{Preprint -- submitted to Journal of Systems and Software}

\begin{document}

\begin{frontmatter}

\title{How Safe Is Your Terraform Pipeline? A Study of CI/CD Gating Practices in Public GitHub Workflows}

\author[inst1]{Nithin Malireddy\corref{cor1}}
\ead{malireddynithin@gmail.com}
\author[inst1]{Ram Karthik}

\cortext[cor1]{Corresponding author}
\affiliation[inst1]{organization={Independent Researcher}}

\begin{abstract}
Terraform and OpenTofu pipelines in GitHub Actions decide whether infrastructure changes reach production reviewed or unreviewed, gated or ungated.
We coded 127 public workflows across 21 variables covering approval gates, credential handling, static analysis, and risk indicators, using a rule-based classifier validated at 92.4\% accuracy (95\% CI [89.8, 94.4]) against hand-coded labels.

Of the 127 included workflows, 96.9\% bypass Terraform's interactive approval prompt, and 40.9\% run with no visible human gate---no environment protection, no approval action, no dispatch confirmation.
OIDC and static credentials split evenly at 40.9\% each; the credential migration is half-finished.
Security scanning covers just 7.0\% of repositories; policy-as-code, 3.1\%; drift detection, 3.1\%.
We classify 14.2\% of workflows as HIGH risk---ungated, push-triggered, running on static credentials---and argue that the public repository ecosystem's default security posture for IaC pipelines needs attention.
\end{abstract}


\end{frontmatter}


\section{Introduction}
\label{sec:intro}

A Terraform \texttt{apply} can delete a database, open a firewall, or grant admin access to a cloud account.
Unlike shipping a buggy function that can be patched in the next deploy, infrastructure mutations are often immediate and hard to reverse.
The CI/CD pipeline that runs \texttt{apply} is therefore the last line of defense: if it lacks a human gate, the only thing standing between a merged pull request and a production change is the pipeline itself.

Recent supply-chain incidents have shown this is not a theoretical concern.
In April 2021, attackers compromised Codecov's bash uploader script, which was embedded in thousands of CI pipelines, and used it to exfiltrate environment variables---including cloud credentials---from every repository that ran it~\cite{codecov2021}.
In March 2025, a supply-chain compromise of the widely-used \texttt{tj-actions/changed-files} GitHub Action similarly exposed secrets from repositories that referenced it~\cite{tjactions2025}.
In both cases, the blast radius depended on exactly the properties we study here: whether the pipeline used static credentials (exfiltrable) or OIDC (not), and whether a human gate stood between the compromised dependency and the \texttt{apply} step.

GitHub Actions is the dominant CI/CD platform for open-source Terraform projects.
Practitioners regularly publish and copy workflow templates, and the configurations in those templates shape what the community considers normal.
Yet there is surprisingly little data on what ``normal'' actually looks like.
How many workflows skip interactive approval?
How many use short-lived OIDC credentials instead of static secrets?
How many run a security scanner before applying?
Without baseline measurements, the community cannot tell whether its practices are improving or which interventions would have the greatest impact.

We address these questions by examining 300 sampled workflows, screening them down to 127, and coding each one across 21 variables.
Our contributions are:
\begin{itemize}
\item A 21-variable codebook for Terraform CI/CD gating practices, grounded in Terraform's security model and GitHub Actions controls.
\item A validated rule-based classifier (92.4\% accuracy) that codes workflows against this codebook, enabling reproducible large-scale measurement.
\item The first empirical baseline of gating prevalence across 127 public workflows, with Wilson confidence intervals, providing a reference point for future longitudinal studies and policy evaluation.
\end{itemize}
The study is organized around five research questions:

\begin{description}
    \item[RQ1] What triggers and branch controls do Terraform workflows use?
    \item[RQ2] How common are approval gates and static checks?
    \item[RQ3] How are cloud credentials managed?
    \item[RQ4] Which combinations of missing controls create the highest risk?
    \item[RQ5] How are destroy operations, drift detection, and fork exposure handled?
\end{description}

The remainder of the paper is structured as follows. Section~\ref{sec:background} provides background on Terraform and GitHub Actions and discusses related work. Section~\ref{sec:method} describes the sampling, codebook, coding, and validation methodology. Section~\ref{sec:results} presents results for each research question. Section~\ref{sec:discussion} discusses implications and recommendations. Section~\ref{sec:threats} addresses threats to validity, and Section~\ref{sec:conclusion} concludes.

\section{Background and Related Work}
\label{sec:background}

\subsection{The Terraform Workflow}

Terraform~\cite{hashicorp_terraform} defines infrastructure in HCL configuration files.
The standard workflow is \texttt{plan} (compute a diff against the current state) and \texttt{apply} (execute it).
OpenTofu~\cite{opentofu} is a community fork with the same interface; Terragrunt~\cite{terragrunt} wraps either tool with extra orchestration.

In a CI/CD pipeline, the interactive approval prompt that \texttt{apply} normally shows is impractical---there is no terminal to type ``yes'' into.
Teams work around this in one of two ways: the \texttt{-auto-approve} flag, which skips the prompt entirely, or applying a saved plan file (\texttt{plan -out=tfplan} followed by \texttt{apply tfplan}), which skips the prompt because the plan has already been computed.
Both approaches shift the approval burden from Terraform itself to whatever controls the pipeline provides.

\subsection{GitHub Actions Controls}

GitHub Actions offers several mechanisms for gating a deployment:
\emph{environments} with optional protection rules (required reviewers, wait timers), which are configured in the repository settings and not visible in the YAML;
\emph{concurrency groups} that prevent overlapping runs;
\emph{path filters} that restrict which file changes trigger a workflow; and
\emph{OIDC federation}~\cite{github_oidc}, where the runner exchanges a short-lived token with the cloud provider instead of using stored credentials.

Manual approval can also be implemented through third-party actions (e.g., \texttt{trstringer/manual-approval}), by requiring a \texttt{workflow\_dispatch} input that forces the operator to choose ``apply,'' or by gating apply behind a comment command like \texttt{/apply} on a pull request.

\subsection{Related Work}

\subsubsection{IaC quality and security}
Schwarz et al.~\cite{schwarz2022} catalogued Terraform anti-patterns; Rahman et al.~\cite{rahman2021} studied security smells in Ansible and Chef.
Dalla Palma et al.~\cite{dallapalma2020} tracked the evolution of IaC quality over repository lifetimes, and Opdebeeck et al.~\cite{opdebeeck2022} identified smells specific to Terraform modules.
Guerriero et al.~\cite{guerriero2019} surveyed IaC adoption through practitioner interviews.
Saavedra and Ferreira~\cite{saavedra2022} built GLITCH, a polyglot security-smell detector that found smells across 196,755 IaC scripts regardless of tool.
Most recently, Verdet et al.~\cite{verdet2025} analysed 812 open-source Terraform projects across AWS, Azure, and GCP, finding that access-control policies are the most adopted security practice while encryption at rest is the most neglected; they also found that repository popularity correlates with security adoption.
Their study examines the \emph{code}; ours examines the \emph{pipeline} that deploys it.

\subsubsection{CI/CD security}
Koishybayev and Kapravelos~\cite{koishybayev2022} analysed the security of GitHub Actions, finding widespread permission over-granting.
Muralee et al.~\cite{muralee2023} extended that work with ARGUS, a taint-analysis framework that found code-injection vulnerabilities in 4,307 workflows across 2.7M analysed.
Ayala and Garcia~\cite{ayala2023} measured adoption across 173,000+ repositories and found that only 37\% have workflows enabled and just 7\% have a security policy---a figure that closely matches our 7.0\% security-scanning rate for Terraform repositories.
Abrokwah and Ghaleb~\cite{abrokwah2026} audited 95 Java workflows against a 30-criterion compliance checklist and found overall compliance at only 28\%, with permission controls at 4\%.
Zahan et al.~\cite{zahan2022} studied software supply-chain threats in CI/CD, and Chiari et al.~\cite{chiari2022} surveyed static analysis techniques for IaC.
The Codecov~\cite{codecov2021} and tj-actions/changed-files~\cite{tjactions2025} incidents demonstrated how a compromised CI dependency can exfiltrate secrets from thousands of repositories.
Our work measures the gating controls that determine whether such an attack can reach \texttt{terraform apply}.

\subsubsection{IaC tooling adoption}
Tools for scanning Terraform configurations---Checkov~\cite{checkov}, tfsec, Trivy, OPA, Sentinel---are well-documented, but their \emph{adoption rate} in CI/CD pipelines has not been measured empirically.
The HashiCorp State of Cloud Strategy survey~\cite{hashicorp_survey} reports self-reported figures; our study measures what workflows actually contain.

\section{Methodology}
\label{sec:method}

\subsection{Sampling and Screening}

On December~18, 2026, we queried GitHub's code search API for workflow files containing \texttt{"terraform apply"} (both \texttt{.yml} and \texttt{.yaml}) and \texttt{"tofu apply"}, finding roughly 42,800 results across the three queries.
We drew 300 candidates using Python's \texttt{random.sample} (seed 42) from multiple result pages.

\begin{figure}[t]
\centering
\includegraphics[width=\columnwidth]{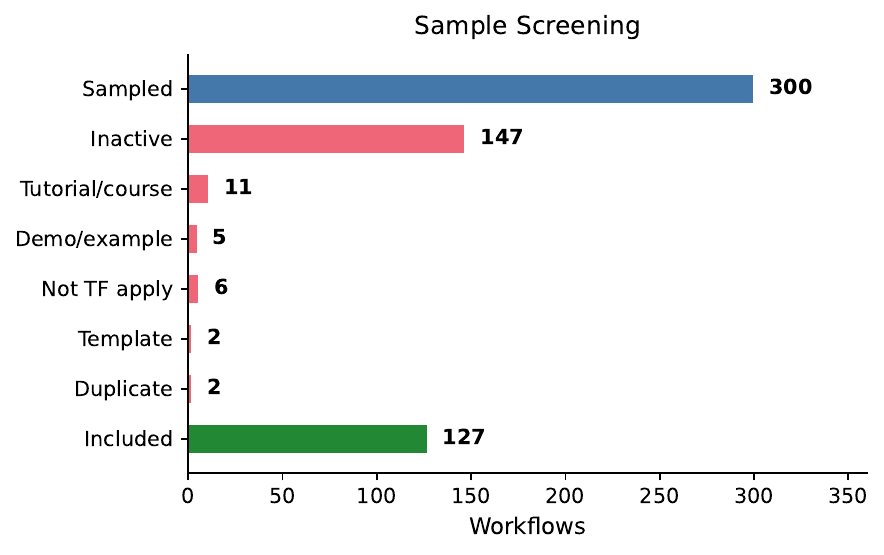}
\caption{Sample screening: 300 candidates to 127 included workflows.}
\label{fig:funnel}
\end{figure}

Candidates were excluded if the repository was a fork, archived, inactive (no push in the past year), a template, tutorial, course assignment, or demo project, or if the workflow contained only \texttt{destroy} without \texttt{apply}.
Duplicate workflows---identical YAML reused across repositories in the same organization---were also removed.
Table~\ref{tab:funnel} and Fig.~\ref{fig:funnel} show the screening funnel.
127 workflows survived.

\subsection{Codebook}

Each included workflow was coded across 21 variables (V01--V21), grouped into deployment patterns (tool, trigger, branch restriction, plan-on-PR), approval gates (auto-approve, saved plan, environment, manual gate), execution controls (concurrency, path filter), credentials (type, provider), static checks (security scan, policy check, lint/validate), and drift-and-destroy indicators (drift job, destroy workflow, destroy gating, fork exposure, orchestrator).

A composite risk flag labels each workflow HIGH, MEDIUM, or LOW.
HIGH requires all of: auto-approve, a push or multi-event trigger, no environment, no manual gate, and static credentials.
MEDIUM requires auto-approve and no visible gate but relaxes the other conditions.
Everything else is LOW.

For variables that may live outside the apply workflow---security scanning (V13), policy checks (V14), linting (V15), drift detection (V16), and destroy (V18)---we examined all files in the repository's \texttt{.github/workflows/} directory, not just the apply file.
A repository gets credit for security scanning if any of its workflows runs Checkov, tfsec, Trivy in IaC mode, Terrascan, KICS, or Snyk IaC on Terraform code.

The codebook, with decision rules and YAML signal examples, is included in the replication package.

\subsection{Coding}

The first author hand-coded 15 pilot workflows with detailed notes, refining the codebook in the process.
The remaining 285 were coded by a rule-based classifier.
The classifier parses each YAML file, identifies jobs containing apply commands, traces which trigger events can reach those jobs (accounting for both job-level and step-level \texttt{if:} conditions), and classifies each variable according to the codebook rules.

\subsection{Validation}

To measure the classifier's accuracy, the first author coded a held-out random sample of 25 workflows (seed 20261219), selected from workflows not used during development, with AI-assisted YAML interpretation followed by author review.
Coding was done blind to classifier output, reading every workflow file in each repository at the analyzed commit (approximately three to five minutes per workflow).

Each of the 47 disagreements was adjudicated: the first author re-read the YAML, decided the correct value, and recorded a brief reason.
A subsequent check of all workflow files in each repository identified nine adjudicated labels that were incorrect for repository-level variables (six lint/validate decisions, two destroy-related, and one unsupported destroy claim); the author verified each correction against the YAML sources before accepting it.
The corrected labels serve as the reference.

The classifier agreed with the reference on 463 of 501 decisions, for an overall accuracy of 92.4\% (95\% CI [89.8, 94.4]).
Ten variables achieved 100\%; the weakest were branch restriction (69.6\%), cloud provider (72.0\%), manual gate (79.2\%), and credential type (80.0\%).
Per-variable results with Wilson intervals appear in Table~\ref{tab:validation}.

Because four variables fall at or below 80\% accuracy, prevalence estimates for those variables carry measurement error beyond the sampling uncertainty captured by Wilson intervals.
We do not report adjusted CIs (which would require assumptions about the error structure), but readers should interpret V03, V08, V11, and V12 findings as approximate, with effective uncertainty substantially wider than the sampling CIs suggest.

After validation, we extended three rules (broader credential patterns for non-standard platforms, additional cloud providers, and tighter Trivy scan-type filtering) and re-coded the full dataset.
Because these changes drew on the validation sample, we report the pre-refinement figure (92.4\%) as the primary estimate; post-refinement accuracy on the same sample was 94.0\%.

\subsection{Limitations}

Our sample covers public repositories that run \texttt{terraform apply} directly in GitHub Actions YAML.
It misses private repos, Terraform Cloud remote runs, Atlantis setups, and workflows that call apply through wrapper scripts.
The included repositories tend to be small (median zero stars), so the results likely overstate the prevalence of risky practices relative to mature organizations~\cite{kalliamvakou2014}.

GitHub environment protection rules are invisible in public YAML.
When we report that 40.9\% of workflows have ``no visible human gate,'' some fraction of those may have required reviewers behind the scenes.
Our figure is a lower bound.

The classifier was validated against a single human coder.
We did not measure inter-coder reliability.

\section{Results}
\label{sec:results}


\begin{table}[t]
\centering
\caption{Sample Screening}
\label{tab:funnel}
\begin{tabular}{lr}
\toprule
Stage & Workflows \\
\midrule
Workflows sampled & 300 \\
\quad Excluded: Inactive & 147 \\
\quad Excluded: Tutorial or course & 11 \\
\quad Excluded: Not Terraform apply & 6 \\
\quad Excluded: Demo or example & 5 \\
\quad Excluded: Template only & 2 \\
\quad Excluded: Duplicate & 2 \\
Included for analysis & 127 \\
\bottomrule
\end{tabular}
\end{table}

\begin{table}[t]
\centering
\caption{Deployment Patterns (RQ1)}
\label{tab:patterns}
\footnotesize\setlength{\tabcolsep}{3pt}
\begin{tabular}{@{}>{\raggedright\arraybackslash}p{0.44\columnwidth}rrr@{}}
\toprule
Measure & $n/N$ & \% & 95\% CI \\
\midrule
\multicolumn{4}{l}{\textit{Event that reaches apply}} \\
Trigger: push & 38/127 & 29.9 & [22.6, 38.4] \\
Trigger: multiple events & 44/127 & 34.6 & [26.9, 43.3] \\
Trigger: manual dispatch only & 33/127 & 26.0 & [19.1, 34.2] \\
Trigger: pull request & 5/127 & 3.9 & [1.7, 8.9] \\
Trigger: other & 7/127 & 5.5 & [2.7, 10.9] \\
\multicolumn{4}{l}{\textit{Review and branch controls}} \\
Plan shown on pull requests & 38/127 & 29.9 & [22.6, 38.4] \\
Apply restricted to a branch$^{a}$ & 57/87 & 65.5 & [55.1, 74.7] \\
\multicolumn{4}{l}{\textit{Tooling}} \\
Tool: Terraform & 120/127 & 94.5 & [89.1, 97.3] \\
Tool: OpenTofu & 6/127 & 4.7 & [2.2, 9.9] \\
Orchestrated by Terraform Cloud & 10/127 & 7.9 & [4.3, 13.9] \\
\bottomrule
\end{tabular}
\par\vspace{2pt}\begin{minipage}{\columnwidth}\footnotesize $N=127$ unless shown. $^{a}$Denominator excludes workflows that apply only on manual dispatch (not applicable).\end{minipage}
\end{table}

\begin{table}[t]
\centering
\caption{Safety Gates and Checks (RQ2)}
\label{tab:gates}
\footnotesize\setlength{\tabcolsep}{3pt}
\begin{tabular}{@{}>{\raggedright\arraybackslash}p{0.44\columnwidth}rrr@{}}
\toprule
Measure & $n/N$ & \% & 95\% CI \\
\midrule
\multicolumn{4}{l}{\textit{Approval and plan integrity}} \\
Apply without interactive approval$^{b}$ & 123/127 & 96.9 & [92.2, 98.8] \\
Applies the reviewed saved plan & 45/127 & 35.4 & [27.7, 44.1] \\
Uses a GitHub environment$^{c}$ & 50/127 & 39.4 & [31.3, 48.1] \\
Other visible manual gate & 40/127 & 31.5 & [24.1, 40.0] \\
No visible human gate$^{d}$ & 52/127 & 40.9 & [32.8, 49.6] \\
\multicolumn{4}{l}{\textit{Execution controls}} \\
Concurrency control & 41/127 & 32.3 & [24.8, 40.8] \\
Path filter on IaC files & 27/127 & 21.3 & [15.0, 29.2] \\
\multicolumn{4}{l}{\textit{Static checks}} \\
Lint / validate (repository) & 82/127 & 64.6 & [55.9, 72.3] \\
Security scan (repository) & 9/127 & 7.1 & [3.8, 12.9] \\
Policy-as-code check (repository) & 4/127 & 3.1 & [1.2, 7.8] \\
\bottomrule
\end{tabular}
\par\vspace{2pt}\begin{minipage}{\columnwidth}\footnotesize $N=127$. $^{b}$\texttt{-auto-approve} or a saved-plan apply that skips the prompt; two workflows' status is unclear. Gates are measured separately below. $^{c}$Presence only; environment protection rules (required reviewers) are not publicly visible. $^{d}$Apply without approval, no environment and no other visible gate. Because some environments may lack reviewers, this is a lower bound on ungated applies. Repository-level checks consider all workflow files in the repository.\end{minipage}
\end{table}

\begin{table}[t]
\centering
\caption{Cloud Credentials and Providers (RQ3)}
\label{tab:creds}
\footnotesize\setlength{\tabcolsep}{3pt}
\begin{tabular}{@{}>{\raggedright\arraybackslash}p{0.44\columnwidth}rrr@{}}
\toprule
Measure & $n/N$ & \% & 95\% CI \\
\midrule
\multicolumn{4}{l}{\textit{Credential type used by the apply job}} \\
Credentials: OIDC federation & 52/127 & 40.9 & [32.8, 49.6] \\
Credentials: static secrets & 52/127 & 40.9 & [32.8, 49.6] \\
Credentials: both & 6/127 & 4.7 & [2.2, 9.9] \\
Credentials: none visible & 14/127 & 11.0 & [6.7, 17.6] \\
Credentials: unclear & 3/127 & 2.4 & [0.8, 6.7] \\
\multicolumn{4}{l}{\textit{Cloud provider}} \\
Provider: AWS & 68/127 & 53.5 & [44.9, 62.0] \\
Provider: GCP & 17/127 & 13.4 & [8.5, 20.4] \\
Provider: Azure & 14/127 & 11.0 & [6.7, 17.6] \\
Provider: Multiple & 3/127 & 2.4 & [0.8, 6.7] \\
Provider: Other & 10/127 & 7.9 & [4.3, 13.9] \\
Provider: Unclear & 15/127 & 11.8 & [7.3, 18.5] \\
\bottomrule
\end{tabular}
\par\vspace{2pt}\begin{minipage}{\columnwidth}\footnotesize $N=127$.\end{minipage}
\end{table}

\begin{table}[t]
\centering
\caption{Risky Combinations, Destroy and Drift (RQ4, RQ5)}
\label{tab:risk}
\footnotesize\setlength{\tabcolsep}{3pt}
\begin{tabular}{@{}>{\raggedright\arraybackslash}p{0.44\columnwidth}rrr@{}}
\toprule
Measure & $n/N$ & \% & 95\% CI \\
\midrule
\multicolumn{4}{l}{\textit{Risk flag}} \\
Risk HIGH$^{e}$ & 18/127 & 14.2 & [9.2, 21.3] \\
Risk MEDIUM & 34/127 & 26.8 & [19.8, 35.1] \\
Risk LOW & 75/127 & 59.1 & [50.4, 67.2] \\
\multicolumn{4}{l}{\textit{Destroy workflows}} \\
Destroy workflow present & 30/127 & 23.6 & [17.1, 31.7] \\
Destroy gated (of destroy workflows) & 4/30 & 13.3 & [5.3, 29.7] \\
\multicolumn{4}{l}{\textit{Fork exposure}} \\
Fork pull requests can reach credentials & 0/127 & 0.0 & [0.0, 2.9] \\
\multicolumn{4}{l}{\textit{Drift detection}} \\
Scheduled drift detection & 4/127 & 3.1 & [1.2, 7.8] \\
Drift reported as issue (of drift jobs) & 3/4 & 75.0 & [30.1, 95.4] \\
\bottomrule
\end{tabular}
\par\vspace{2pt}\begin{minipage}{\columnwidth}\footnotesize $N=127$ unless shown. $^{e}$HIGH: no approval, triggered by push or multiple events, no environment, no other visible gate, and static credentials. MEDIUM: no approval and no visible gate, but not all HIGH conditions. LOW: all others. The flag is a coarse screening indicator, not a vulnerability finding.\end{minipage}
\end{table}

\begin{table}[t]
\centering
\caption{Apply Without Approval by Credential Type}
\label{tab:xtab}
\scriptsize\setlength{\tabcolsep}{2.5pt}
\begin{tabular}{@{}lrrrrrr@{}}
\toprule
Auto-appr. & OIDC & Static & Both & None & Uncl. & Total \\
\midrule
Yes & 51 & 51 & 6 & 14 & 1 & 123 \\
No & 1 & 1 & 0 & 0 & 0 & 2 \\
Unclear & 0 & 0 & 0 & 0 & 2 & 2 \\
\bottomrule
\end{tabular}
\end{table}

\begin{table}[t]
\centering
\caption{Classifier Accuracy Against Human Coding}
\label{tab:validation}
\footnotesize\setlength{\tabcolsep}{3pt}
\begin{tabular}{@{}>{\raggedright\arraybackslash}p{0.44\columnwidth}rrr@{}}
\toprule
Measure & $n/N$ & \% & 95\% CI \\
\midrule
V01 Tool & 24/24 & 100.0 & [86.2, 100.0] \\
V02 Apply trigger & 21/24 & 87.5 & [69.0, 95.7] \\
V03 Branch restricted & 16/23 & 69.6 & [49.1, 84.4] \\
V04 Plan on PR & 23/25 & 92.0 & [75.0, 97.8] \\
V05 Auto-approve & 21/21 & 100.0 & [84.5, 100.0] \\
V06 Saved plan applied & 22/22 & 100.0 & [85.1, 100.0] \\
V07 Environment used & 24/24 & 100.0 & [86.2, 100.0] \\
V08 Other manual gate & 19/24 & 79.2 & [59.5, 90.8] \\
V09 Concurrency & 24/25 & 96.0 & [80.5, 99.3] \\
V10 Path filter & 23/24 & 95.8 & [79.8, 99.3] \\
V11 Credential type & 20/25 & 80.0 & [60.9, 91.1] \\
V12 Cloud provider & 18/25 & 72.0 & [52.4, 85.7] \\
V13 Security scan & 21/23 & 91.3 & [73.2, 97.6] \\
V14 Policy check & 23/23 & 100.0 & [85.7, 100.0] \\
V15 Lint / validate & 23/23 & 100.0 & [85.7, 100.0] \\
V16 Drift job & 25/25 & 100.0 & [86.7, 100.0] \\
V17 Drift alert & 25/25 & 100.0 & [86.7, 100.0] \\
V18 Destroy workflow & 23/23 & 100.0 & [85.7, 100.0] \\
V19 Destroy gated & 19/23 & 82.6 & [62.9, 93.0] \\
V20 Fork exposure & 25/25 & 100.0 & [86.7, 100.0] \\
V21 Orchestrator & 24/25 & 96.0 & [80.5, 99.3] \\
\textbf{All decisions} & 463/501 & 92.4 & [89.8, 94.4] \\
\bottomrule
\end{tabular}
\par\vspace{2pt}\begin{minipage}{\columnwidth}\footnotesize Random sample of 25 workflows (seed 20261219) excluding workflows used in development; reference labels are the first author's codes after adjudication. Accuracy is for the classifier before post-validation rule changes (pre-refinement estimate); blank human codes excluded. After rule changes, overall accuracy on the same sample was 94.0\%.\end{minipage}
\end{table}

\subsection{RQ1: Deployment Patterns}

Terraform is used in 94.5\% of the sample; OpenTofu accounts for 4.7\% (Table~\ref{tab:patterns}).
The most common way for a push to reach \texttt{apply} is through a multi-event trigger (34.6\%), usually a workflow that fires on both pushes to \texttt{main} and manual dispatch.
Pure push triggers account for 29.7\%, manual dispatch alone for 26.8\%.
Direct pull-request-triggered applies are rare (3.9\%).

Among the 87 workflows where branch restriction is applicable (excluding dispatch-only workflows), 65.5\% restrict apply to named branches.
That still leaves a third of non-dispatch workflows where any push to any branch can reach apply.
(Caveat: the classifier's accuracy on branch restriction is 69.6\%, so this figure carries meaningful measurement uncertainty beyond the sampling CI.)

Plan-on-PR---running \texttt{terraform plan} on pull requests so reviewers can see the diff before merge---is present in only 29.9\% of workflows.
The majority of repositories merge Terraform changes without a visible plan review.

\subsection{RQ2: Safety Gates and Static Checks}

123 of 127 workflows (96.9\%) suppress the interactive prompt; one additional workflow delegates to a reusable workflow whose behavior could not be determined (Table~\ref{tab:gates}).
That is unsurprising---CI cannot type ``yes''---but it means every pipeline must provide its own gate, and many do not.

39.4\% reference a GitHub environment on the apply job.
31.5\% use a separate manual gate (approval action, dispatch confirmation, or comment trigger).
Adding these up would double-count workflows that use both, so the cleaner metric is the complement: \textbf{40.9\% have no visible gate at all}.

Saved-plan integrity---where apply consumes the exact plan file produced earlier, rather than re-planning---is present in 35.2\% of workflows.
The other 64.6\% re-plan at apply time (one workflow's status is unclear).
If the state changes between the reviewed plan and the actual apply, the executed changes may differ from what was reviewed.

\begin{figure}[t]
\centering
\includegraphics[width=\columnwidth]{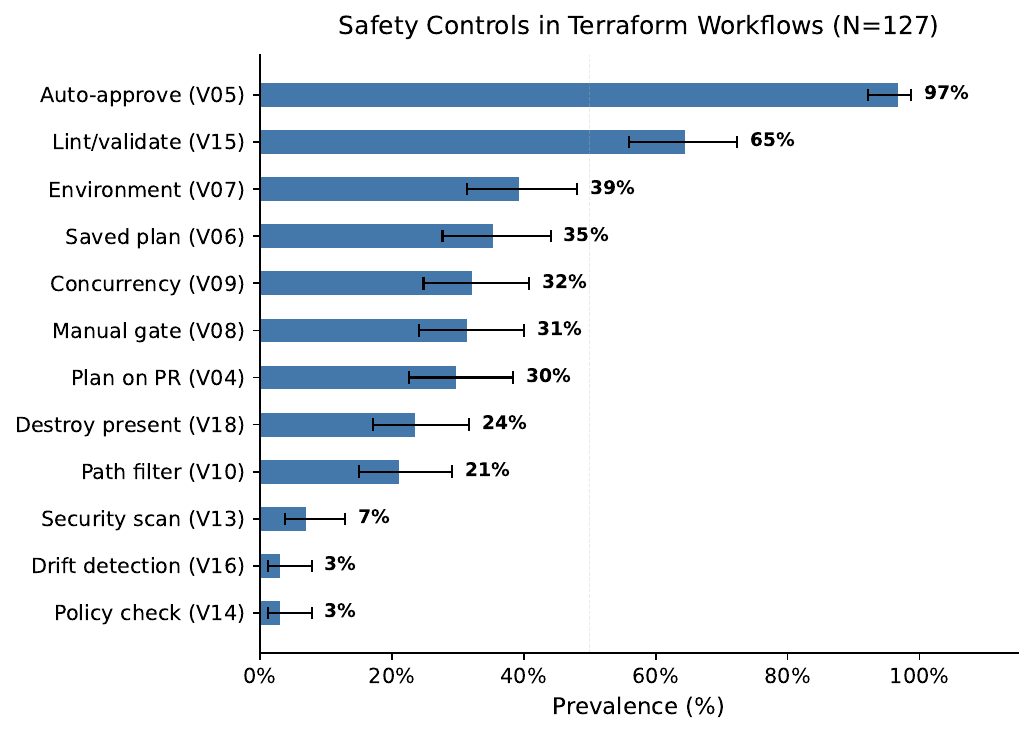}
\caption{Prevalence of safety controls across 127 Terraform workflows. Error bars show 95\% Wilson confidence intervals.}
\label{fig:prevalence}
\end{figure}

Linting or validation (\texttt{terraform validate}, \texttt{fmt -check}) appears in 64.6\% of repositories when all workflow files are considered.
But dedicated security scanning (Checkov, tfsec, Trivy in IaC mode) drops to 7.0\%, and policy-as-code (OPA, Sentinel, Conftest) to 3.1\%.
The gap between ``does the code parse'' and ``is the code safe'' is wide.
Fig.~\ref{fig:prevalence} summarizes the prevalence of all measured controls.

\subsection{RQ3: Credentials}

OIDC federation and static secrets each account for 40.9\% of workflows (Table~\ref{tab:creds}).
Another 4.7\% use both; 11.7\% show no visible cloud credentials (often because credentials are injected by a self-hosted runner or a reusable workflow).

AWS dominates at 53.1\%, followed by GCP (13.3\%) and Azure (11.7\%).
(The classifier's accuracy on cloud provider is 72.0\%, primarily confusing non-standard providers with ``Unclear''; the AWS/Azure/GCP figures are more reliable than the Other/Unclear split.)

The 40/40 split is a snapshot of a transition in progress.
GitHub and all three major cloud providers now support OIDC natively, and best-practice guides recommend it.
That half the sample still relies on stored access keys suggests the transition has stalled among smaller, public projects.

\subsection{RQ4: Risky Combinations}

\begin{figure}[t]
\centering
\includegraphics[width=0.65\columnwidth]{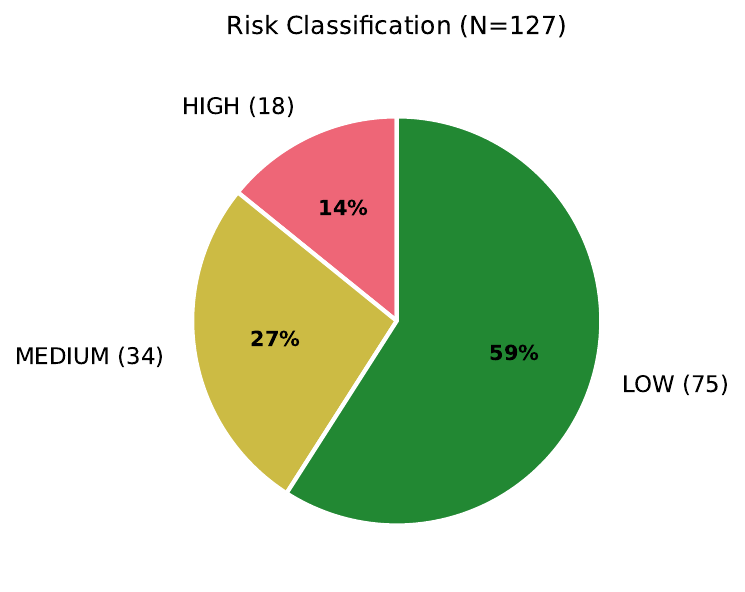}
\caption{Risk classification of 127 included workflows.}
\label{fig:risk}
\end{figure}

The risk flag (Table~\ref{tab:risk} and Fig.~\ref{fig:risk}) labels 14.2\% of workflows HIGH, 26.8\% MEDIUM, and 59.1\% LOW.

The 18 HIGH-risk workflows are the most concerning subset: they apply without approval, fire on push (not requiring someone to manually trigger the run), have no environment and no other gate, and authenticate with static secrets.
An attacker who gains push access---through a compromised maintainer account, a malicious dependency, or a repository transfer---can apply arbitrary infrastructure changes with no human in the loop and long-lived cloud credentials available.

\begin{figure}[t]
\centering
\includegraphics[width=\columnwidth]{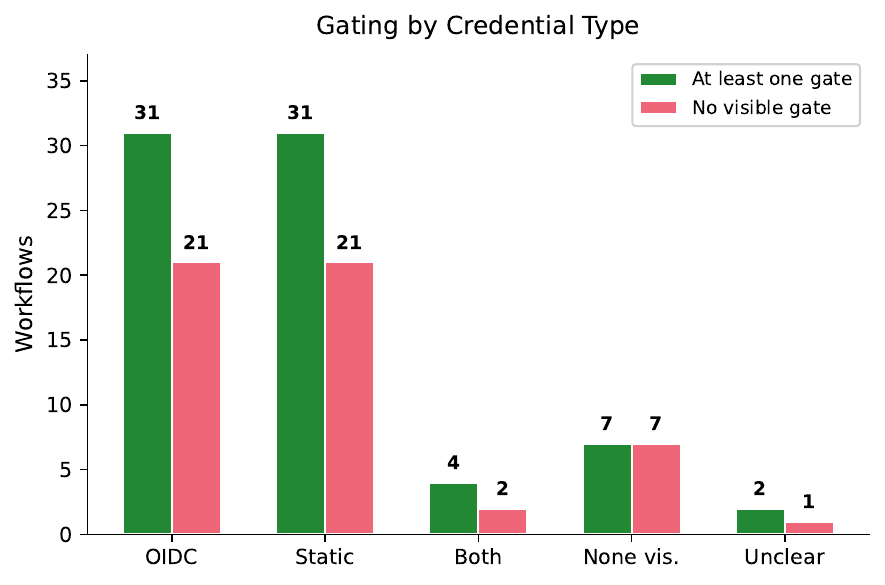}
\caption{Gating status by credential type. OIDC and static-secret workflows have identical gating rates (31 gated, 21 ungated each).}
\label{fig:cred_gating}
\end{figure}

Table~\ref{tab:xtab} cross-tabulates auto-approve by credential type.
Of the 52 fully ungated workflows, 21 use static credentials (the HIGH subset, modulo trigger type) and 21 use OIDC.
OIDC limits the blast radius by producing short-lived tokens, but it does not prevent the unauthorized apply itself.
Fig.~\ref{fig:cred_gating} shows that credential type and gating are independent in this sample.

\subsection{RQ5: Destroy, Drift, and Fork Exposure}

23.4\% of workflows can run \texttt{terraform destroy}.
Only 4 of those 30 (13.3\%) gate the destroy behind an environment or approval step.
The other 26 can delete infrastructure with the same (lack of) controls as a regular apply.

Drift detection---a scheduled \texttt{plan -detailed-exitcode} that alerts when real infrastructure diverges from the Terraform state---exists in 3.1\% of repositories.
Three of the four report drift by opening a GitHub issue.

No workflows in our sample expose the fork-pull-request anti-pattern (\texttt{pull\_request\_target} checking out untrusted code with secrets available).

\section{Discussion}
\label{sec:discussion}

\subsection{Forty Percent Ungated: Security Implications}

The 40.9\% ungated figure is the finding most likely to surprise practitioners, and it deserves both a caveat and a threat analysis.

The caveat: GitHub environments can have required reviewers that are not visible in the YAML.
If even half of the 39.4\% of workflows referencing an environment also have a reviewer requirement, the true ungated rate would be lower.
But it would still not be low.
And the 40.9\% that show \emph{no environment at all} have no mechanism for invisible protection.

The threat: consider what an attacker can do in an ungated pipeline.
If they gain push access to the repository---through a compromised maintainer credential, a malicious pull request that gets merged, or a dependency substitution---they can modify the Terraform configuration and have it applied to production infrastructure automatically, with no human review.
In the 18 HIGH-risk workflows (14.2\%), the attacker also gains access to long-lived static cloud credentials.
The Codecov incident~\cite{codecov2021} demonstrated this exact attack surface at scale: a compromised CI script exfiltrated credentials from pipelines that lacked both OIDC (which produces non-exfiltrable tokens) and gating (which would have required human approval before the compromised step could execute).

The practical risk depends on context.
A personal project with a single maintainer pushing to \texttt{main} and deploying a static site is not the same threat as a multi-contributor repository managing production databases.
Our sample, with its median of zero stars, skews toward the former.
But templates written for toy projects get copied into production, and the patterns we measured---\texttt{-auto-approve}, no environment, static credentials---tend to follow.
Koishybayev and Kapravelos~\cite{koishybayev2022} found similar patterns of permission over-granting in GitHub Actions workflows more broadly; our data shows this extends specifically to the infrastructure layer, where the consequences of over-granting are more severe.

\subsection{The Credential Transition}

OIDC adoption at 40.9\% is higher than we expected for a sample of mostly small projects.
GitHub's promotion of OIDC~\cite{github_oidc} and the \texttt{aws-actions/configure-aws-credentials} action's default support for it have clearly moved the needle.
The HashiCorp State of Cloud Strategy survey~\cite{hashicorp_survey} reports broader adoption figures from self-reported data; our measurement of actual workflow configurations provides a complementary, objective view.
That 40.9\% of workflows still use static keys indicates the transition has not reached the long tail of public repositories.

From a security standpoint, the credential type determines the blast radius of a supply-chain compromise.
OIDC tokens are scoped to the workflow run and expire within minutes; an attacker who exfiltrates one gains a narrow window.
Static access keys, by contrast, are valid until manually rotated---often months or years---and grant whatever permissions the IAM user or service account holds.
The 18 HIGH-risk workflows combine static credentials with ungated apply on a push trigger: the maximum-exposure configuration.
Migrating these to OIDC would not add a human gate, but it would eliminate the most dangerous exfiltration vector.

\subsection{Where the Tools Are---and Aren't}

64\% of repositories lint their Terraform code; 7\% scan it for security issues.
The gap reflects a tooling-awareness problem more than a tooling-availability problem.
\texttt{terraform validate} is built in and costs nothing to add.
Checkov and tfsec are free and take minutes to integrate.
But adding a security scanner to a workflow requires knowing it exists and deciding it matters, and our data suggests that decision has not been made in 93\% of public Terraform repositories.

Policy-as-code (3.1\%) and drift detection (3.1\%) are niche practices in this sample, likely because they require more infrastructure (an OPA server, a scheduled workflow with alerting) and are associated with mature platform teams rather than individual developers.

\subsection{Sensitivity to Repository Maturity}

Our sample is dominated by small repositories (median zero stars; 106 of 127 have fewer than five).
To check whether the findings are driven by throwaway projects, we split the sample at five stars.
The stratum with five or more stars ($n=21$) is too small for reliable estimates, but the patterns are similar: the ungated rate is 43\% (vs.\ 40\% below five stars), auto-approve is 95\% (vs.\ 96\%), and security scanning is 10\% (vs.\ 7\%).
The key findings do not reverse at higher maturity, though a larger study stratified by repository maturity would be needed to confirm whether they hold for production-scale projects.

\subsection{Recommendations}

Five changes would meaningfully improve the security posture of Terraform pipelines:
(1)~add a GitHub environment with a required reviewer to the apply job;
(2)~replace static cloud credentials with OIDC;
(3)~use \texttt{plan -out} and \texttt{apply tfplan} to preserve plan integrity;
(4)~add Checkov or tfsec to the PR workflow;
(5)~gate any \texttt{destroy} step behind an approval.
None of these changes takes more than an hour.

\subsection{Future Directions}

This study covers one slice of the IaC deployment landscape.
Terraform Cloud and Atlantis users, private repositories, and organizations with platform engineering teams likely exhibit different patterns.
Reaching those populations requires either organizational partnerships or analyzing Terraform Cloud's public usage data.

A longitudinal design---sampling the same population every six months---could track the OIDC adoption curve and measure whether community guidance actually shifts behavior.
And the relationship between repository maturity (contributors, stars, CI complexity) and security practices is worth modeling: if security gates correlate with project size, that tells us something about where intervention is most needed.

\section{Threats to Validity}
\label{sec:threats}

\textbf{Construct validity.}
We measure the \emph{presence} of controls in YAML, not their effectiveness.
An environment with a reviewer who always clicks ``approve'' is functionally ungated; our coding cannot distinguish it.
The risk flag is a screening heuristic that combines five binary indicators, not a vulnerability assessment.
Variables coded at the repository level (V13--V16, V18) may overcount if a scanner in another workflow targets application code rather than Terraform configurations; we mitigated this by checking scan-type settings for general-purpose tools like Trivy.

\textbf{Internal validity.}
The classifier is 92.4\% accurate overall but falls at or below 80\% for four variables: branch restriction (69.6\%), cloud provider (72.0\%), manual gate (79.2\%), and credential type (80.0\%).
Per-variable confidence intervals are wide at $n=25$ (e.g., 49--84\% for V03).
Prevalence figures for those variables carry additional uncertainty beyond the sampling CIs.
The classifier was validated against a single human coder; we did not measure inter-coder reliability, so variable definitions that are ambiguous in the codebook may be resolved differently by other researchers.
Three classification rules were extended after validation, and we report both the pre-change (92.4\%) and post-change (94.0\%) accuracy to flag the optimism.

\textbf{External validity.}
Our sample is a convenience sample of public repositories with literal \texttt{terraform apply} in GitHub Actions YAML.
It excludes private repositories, Terraform Cloud remote runs, Atlantis-based workflows, and teams using wrapper scripts---all of which are more common in mature organizations~\cite{kalliamvakou2014}.
The median repository in our sample has zero stars; 106 of 127 have fewer than five.
Our sensitivity analysis (Section~\ref{sec:discussion}) found that key findings do not reverse at higher star counts, but the high-star stratum ($n=21$) is too small for reliable separate estimates.
Results should be interpreted as describing the publicly visible Terraform CI/CD ecosystem, not enterprise practice.

\textbf{Reliability.}
The final classifier and coded dataset are provided to support replication, along with the YAML files for all included workflows and pilot candidates, and the hand-coded validation and adjudication sheets.
The classifier is deterministic---given the same YAML, it produces the same codes.
Original pre-refinement classifier predictions are unavailable because the adjudication was performed after three rules were extended; this limits independent reproduction of the primary validation estimate.
We report the pre-refinement figure (92.4\%) as the primary estimate to avoid overstating accuracy.

\section{Conclusion}
\label{sec:conclusion}

We examined 127 public Terraform workflows and found that most suppress interactive approval (96.9\%), two in five have no visible human gate (40.9\%), and static credentials are as common as OIDC (40.9\% each).
Security scanning reaches 7\% of repositories; policy-as-code and drift detection, about 3\% each.
14.2\% of workflows combine the worst properties: ungated, push-triggered, with static credentials.

These are not vulnerabilities in Terraform itself.
They are configuration choices---defaults that the community has settled into, often by copying templates that were never designed for production.
Improving them requires no new technology, just awareness and a few lines of YAML.

The classifier and codebook we release enable continuous monitoring of these practices.
As GitHub Actions evolves and the community responds to incidents like the tj-actions compromise, re-running this measurement on fresh samples can track whether the needle is moving---on OIDC adoption, on gating, on security scanning---or whether the defaults persist.

\section*{Data Availability}

The replication package---including the coded workbook, classifier source code, all sampled YAML files, the hand-coded validation sample, and the adjudication sheet---is available at \url{https://doi.org/10.5281/zenodo.25546273}.

\section*{Acknowledgment}

Claude (Anthropic) assisted with developing the data-collection pipeline and rule-based classifier, drafting the study protocol and codebook, reviewing the validation data (including identifying the nine repository-level label corrections, which the author verified), and drafting portions of the manuscript.
The author coded the 15 pilot workflows and the 25-workflow validation sample by hand, made all final coding and adjudication decisions, and takes full responsibility for the content.

\section*{CRediT authorship contribution statement}

\textbf{Nithin Malireddy:} Conceptualization, Methodology, Software, Validation, Formal analysis, Investigation, Data curation, Writing -- original draft, Writing -- review \& editing, Visualization.
\textbf{Ram Karthik:} Validation, Writing -- review \& editing.

\section*{Declaration of competing interest}

The authors declare that they have no known competing financial interests or personal relationships that could have appeared to influence the work reported in this paper.

\bibliographystyle{elsarticle-num}

\end{document}